\documentclass[final,onefignum,onetabnum]{siamonline250211}
\usepackage{amsmath,amssymb,mathtools}
\usepackage{graphicx,booktabs,multirow,array}
\usepackage{needspace,placeins}
\usepackage[nopatch=eqnum]{microtype}
\headers{Green Reciprocity for Normal Orientation}{Zuoqiang Shi}
\title{Green Reciprocity for Normal Orientation\thanks{This work was supported by Beijing Natural Science Foundation Z260001 and National Natural Science Foundation of China (NSFC) 12671475.}}
\author{Zuoqiang Shi\thanks{Yau Mathematical Sciences Center,
Tsinghua University, Beijing, China, and Yanqi Lake Beijing Institute of
Mathematical Sciences and Applications, Beijing, China
(\email{zqshi@tsinghua.edu.cn}).}}
\hypersetup{pdftitle={Green Reciprocity for Normal Orientation},
 pdfauthor={Zuoqiang Shi},pdfkeywords={Green reciprocity, normal orientation, identifiability, Sobolev stability}}

\newcommand{\R}{\mathbb R}
\newcommand{\ds}{\operatorname{div}_{\Sigma}}
\newcommand{\grad}{\nabla_{\Sigma}}
\newcommand{\ran}{\operatorname{Ran}}
\newcommand{\pv}{\operatorname{p.v.}}
\newcommand{\D}{\mathcal D}

\begin{document}
\maketitle
\begin{abstract}
We formulate global normal orientation as a continuous linear inverse
problem combining the Gauss formula with weak Green reciprocity. The
unknown is an unconstrained vector field on a smooth embedded boundary.
For a bounded, locally one-sided smooth domain with finitely many boundary
components, we prove that the unique smooth solution is its outward unit
normal. If the region tree has maximum nesting depth $L$, then $L+3$
fixed second-argument probe families suffice, each retaining all smooth
tests in the first argument. Threshold traces recover the normal
coefficient layer by layer, and coordinate traces determine the tangential
field. The resulting reconstruction characterizes exactly compatible
perturbations and yields coercivity in a Sobolev graph space. Finite-family
and weighted full-data least squares consequently have unique solutions
with geometry-dependent Lipschitz bounds. We develop a point-cloud orientation
algorithm as a discrete approximation of this model, using hierarchical
kernel evaluation and scaled LSQR. Comparisons with G3R on analytic surfaces
and retrospective datasets assess orientation and reconstruction on clean
inputs. The implementation and benchmark results are available at
\url{https://github.com/shizqi/Green-reciprocal}.
\end{abstract}


\section{Introduction}\label{sec:intro}

A consistent normal field connects sampled geometry to the inside--outside
structure needed by Poisson surface reconstruction and its screened variant
\cite{Kazhdan2006Poisson,ScreenedPoisson2013}. Local tangent estimation
determines a normal line, whereas outward orientation requires global
information. In particular, orienting every component away from its own
bounded interior gives the wrong material orientation on cavity walls.
We study this problem on a prescribed smooth embedded boundary by combining
the Gauss formula with weak Green reciprocity (GR). The unknown is an
arbitrary boundary vector field, with neither unit length nor membership
in the normal bundle imposed in advance.

Local normal estimation includes generalized Voronoi covariance measures
\cite{Cuel2015RobustGeometry} and crease-aware principal component analysis (PCA)
\cite{Law2026CreaseNormals}. Global orientation methods propagate signs
through graphs \cite{Hoppe1992,Jakob2019Parallel}, combine learned local
orientations with dipole fields \cite{Metzer2021Dipole}, or use linear and
stochastic formulations \cite{Gotsman2024Linear,Huang2024Stochastic}.
Other approaches recover a relaxed sign field on a Delaunay graph
\cite{Fu2025Delaunay} or optimize an electrostatic particle field to be orthogonal to
estimated tangent planes \cite{Wang2026Electrostatic}.

Variational reconstruction fits surfaces directly to point positions.
Distance-weighted level-set energies \cite{Zhao2000Variational} admit
semi-implicit and augmented-Lagrangian solvers \cite{He2021FastSurface}.
Curvature \cite{He2020Curvature} and PCA-derived normal information
\cite{Liu2026PCASurface} provide additional regularization.
Region-based formulations use convexified binary segmentation
\cite{Liang2013ConvexSurface} or indicator functions evolved by heat-kernel
convolution and thresholding \cite{Wang2021Threshold}. A recent preprint
combines the latter approach with operator splitting for curvature
regularization \cite{Hu2026ThresholdCurvature}.

Implicit reconstruction can also use unoriented points through constrained
quadratic optimization \cite{Huang2019Variational} or alternate surface
reconstruction with normal updates \cite{Hou2022IPSR}. Learning-based
methods combine local and global shape information \cite{Erler2020Points2Surf}
or differentiate through Poisson reconstruction \cite{Peng2021SAP}.
Our focus is the underlying boundary-field inverse problem: its nullspace,
compatible observations, and stability on a prescribed surface.

Gauss and winding-number methods are particularly close to this viewpoint.
Generalized and fast winding numbers encode inside--outside information
\cite{Jacobson2013,Barill2018FastWinding}. Parametric Gauss reconstruction
(PGR) estimates area-weighted normals from an underdetermined Gauss system
using regularization \cite{Lin2022}. Convection augmented Gauss reconstruction
(CAGR), anisotropic Gauss reconstruction (AGR), and Green's third identity
reconstruction (G3R) add constraints through modified differential operators
or harmonic identities \cite{Ma2025CAGR,Ma2025AGR,Wu2026}.
Other orientation models regularize the winding-number field
\cite{Xu2023GCNO} or couple Gauss residuals to its gradient
\cite{Lin2024WNNC}. \Cref{sec:model_motivation} develops the progression
from Gauss reconstruction to our reciprocity model.

G3R identifies the tangential Gauss nullspace and eliminates it using
constant and coordinate harmonic tests. Its normal-direction nullspace
remains to be characterized \cite[p.~9]{Wu2026}. In GR, depth-threshold
traces recover the normal coefficient across the region tree, after which
coordinate traces recover the tangential field. This construction builds on
inverse-potential nullspace analysis \cite{Baratchart2021Decomposition}
and classical layer potentials, jump relations, and symmetrization
\cite{McLean2000,Ando2025}. The maximum principle and Hopf's lemma
\cite{GilbargTrudinger2001} give the strict signs needed for successive
recovery of nested boundary layers.

The contributions are threefold.
\begin{enumerate}
\item \emph{A mathematical model for normal orientation.}
We combine the Gauss formula with weak Green reciprocity into a continuous
linear inverse problem that determines the direction and unit magnitude
of an unconstrained boundary vector field (\cref{sec:model_motivation}).
\item \emph{Existence, uniqueness, and stability.}
On a bounded, locally one-sided smooth domain with finitely many boundary
components, the outward unit normal is the unique smooth solution
(\cref{thm:id}). Constructive recovery characterizes compatible full data
and yields unique least-squares solutions with geometry-dependent Lipschitz
bounds in the specified data Hilbert spaces
(\cref{thm:compat,thm:coerc}). The Gauss residual is measured one Sobolev
derivative higher than the recovered coefficient.
\item \emph{An efficient point-cloud algorithm.}
We approximate the continuous model using sampled constraints, hierarchical
kernel evaluation, and diagonally scaled LSQR (\cref{sec:approximation}),
and compare orientation and reconstruction with G3R on analytic surfaces
and a retrospective multi-dataset collection (\cref{sec:empirical}).
\end{enumerate}

\Cref{sec:model_motivation} derives the model.
\Cref{sec:model,sec:identifiability,sec:compatibility,sec:least_squares}
develop its analytical setting, identifiability, compatibility, and stability.
\Cref{sec:approximation,sec:empirical} present the algorithm and experiments.

\section{From Gauss reconstruction to a reciprocity model}
\label{sec:model_motivation}

\subsection{The Gauss formula and the missing orientation constraints}
Let $\Sigma=\partial\Omega$ be the boundary of a bounded smooth domain
with outward unit normal $\nu$. The precise geometric assumptions, which
allow disconnected components and nested cavities, are given in
\cref{sec:model}. With
$G(x,y)=(4\pi|x-y|)^{-1}$ and $-\Delta_yG(x,y)=\delta_x(y)$, the
Gauss formula expresses the indicator of $\Omega$ as
\begin{equation}\label{eq:gauss_indicator}
 -\int_\Sigma\nabla_yG(x,y)\cdot\nu(y)\,dS_y
 =\mathbf1_\Omega(x),\qquad x\notin\Sigma.
\end{equation}
Its average trace on the smooth boundary is $1/2$. Consequently, if
the normal field is replaced by an unknown vector field $m$, the
boundary equation is
\begin{equation}\label{eq:gauss_alone}
 \mathcal Gm(x):=\pv\int_\Sigma\nabla_yG(x,y)\cdot m(y)\,dS_y
 =-\tfrac12,\qquad x\in\Sigma.
\end{equation}
This identity motivates recovery of normals from unoriented geometry,
followed by evaluation of an implicit field for surface reconstruction.

Parametric Gauss reconstruction (PGR) \cite{Lin2022} follows this
approach by treating area-weighted normals as free vector parameters.
For $N$ samples, its boundary constraints give $N$ scalar equations
for $3N$ scalar unknowns. In the sign convention of
\eqref{eq:gauss_alone}, the system has the form
\[
 A_G\mu=-\tfrac12\mathbf1,\qquad
 A_G\in\R^{N\times3N},\quad \mu\in\R^{3N}.
\]
Thus $\dim\ker A_G\geq2N$. Whenever the equations are consistent,
they cannot determine a unique vector solution. PGR computes a regularized vector estimate
through an additional algebraic prescription, using a
dual solve of the form
\begin{equation}\label{eq:pgr_regularization}
 \bigl[A_GA_G^T+(\alpha-1)\operatorname{diag}(A_GA_G^T)\bigr]\xi
 =-\tfrac12\mathbf1,\qquad \mu=A_G^T\xi.
\end{equation}
Here $\alpha$ controls the imposed diagonal regularization. The sign
has been converted from PGR's positive winding-number convention.
The regularized estimate need not satisfy the original equations exactly.
Such regularization supplies a numerical selection rule beyond the
Gauss identity itself. It does not remove the nonuniqueness of the
underlying Gauss-only model.

The ambiguity also occurs before discretization. If $\tau$ is a
smooth tangential field, surface integration by parts gives
\[
 \mathcal G\tau(x)
 =-\int_\Sigma G(x,y)\operatorname{div}_\Sigma\tau(y)\,dS_y.
\]
Every divergence-free tangential field is therefore invisible to the
Gauss constraint, so $\nu+\tau$ satisfies the same equation as $\nu$.
This nullspace is discussed in G3R \cite{Wu2026} and in more general
inverse-potential theory \cite{Baratchart2021Decomposition}.
The modeling issue is consequently to identify additional geometric
identities that distinguish the true normal within this ambiguity.

\subsection{Augmenting Gauss constraints}
Several subsequent methods pursue this direction by enriching the
equations rather than relying on the Gauss boundary value alone.
Convection augmented Gauss reconstruction (CAGR) \cite{Ma2025CAGR}
adds a convection term to the underlying differential operator.
Varying the velocity field supplies additional equations that use
directional information. Anisotropic Gauss reconstruction (AGR)
\cite{Ma2025AGR} obtains further constraints by varying anisotropic
Laplace coefficients. Green's third identity reconstruction (G3R)
\cite{Wu2026} instead couples the unknown field to harmonic test
functions through Green's third identity. Its constant and coordinate
tests eliminate purely tangential, divergence-free perturbations.
These methods share the aim of recovering orientation through a
richer set of constraints. Increasing their number alone, however,
does not establish existence, uniqueness, and stability of the
resulting continuous inverse problem. In particular, G3R leaves a
rigorous characterization of its normal-direction nullspace open
\cite[p.~9]{Wu2026}.

Our construction follows this constraint-based approach using Green
reciprocity for pairs of scalar harmonic potentials. The task is to
derive identities satisfied by the outward normal and prove that
their joint information with the Gauss formula determines that field
stably, without prescribing its direction or magnitude in advance.

\subsection{The Green-reciprocity orientation model}
For smooth scalar densities $\rho$ and $\eta$ on $\Sigma$, define
the single-layer potential and its continuous boundary trace by
\[
 S\rho(z)=\int_\Sigma G(z,y)\rho(y)\,dS_y,\qquad
 V\rho=S\rho|_\Sigma.
\]
Write $\nabla^{\pv}S\rho$ for the average of its two boundary
gradient traces. The potentials $S\rho$ and $S\eta$ are harmonic
in $\Omega$, so Green's second identity gives
\[
 \int_\Sigma\bigl[(V\rho)\partial_\nu^iS\eta
                    -(V\eta)\partial_\nu^iS\rho\bigr]dS=0,
\]
where $i$ denotes the trace from $\Omega$.
The normal jump relation is
$\partial_\nu^iS\rho=\nu\cdot\nabla^{\pv}S\rho+\rho/2$.
On replacing the interior traces by their averages, the jump terms
cancel because $V$ is symmetric:
$\langle V\rho,\eta\rangle=\langle V\eta,\rho\rangle$.
This yields a reciprocity constraint linear in the normal field.

For an arbitrary $m\in C^\infty(\Sigma,\R^3)$, set
\begin{equation}\label{eq:reciprocity_form}
 B_m(\rho,\eta)=\int_\Sigma\bigl[
 (V\rho)m\cdot\nabla^{\pv}S\eta
 -(V\eta)m\cdot\nabla^{\pv}S\rho\bigr]dS.
\end{equation}
The proposed Green-reciprocity (GR) orientation model is
\begin{equation}\label{eq:gr}
 \mathcal Gm=-\tfrac12,\qquad B_m(\rho,\eta)=0
 \quad\text{for all }\rho,\eta\in C^\infty(\Sigma).
\end{equation}
The weak expression \eqref{eq:reciprocity_form} is the definition.
It avoids a pointwise product of singular boundary kernels.
All constraints use surface positions, unoriented area measure, and
the scalar kernel. The normal $\nu$ appears in their derivation and
analysis, but is not an input to the equations. Neither $|m|=1$ nor
membership in the normal bundle is imposed.

The Gauss formula and Green's second identity establish existence:
$m=\nu$ satisfies \eqref{eq:gr}. We prove that it is the unique
smooth solution in \cref{thm:id}, including on boundaries with
arbitrary finite nesting. The proof recovers the normal and tangential
parts of $m-\nu$ through explicit function-valued probe families.
It also gives a constructive test for exact compatibility of perturbed
full data (\cref{thm:compat}) and a fixed-geometry Sobolev stability
estimate (\cref{thm:coerc}). For observations in the specified data Hilbert spaces, including data
outside the range of the exact model, the associated least-squares
problems have unique solutions
that depend Lipschitz continuously on the observations
(\cref{cor:finiteLS,thm:fullLS}). These results establish the precise
existence, uniqueness, and stability properties of the continuous
orientation problem. The point-cloud algorithm in
\cref{sec:approximation} approximates this model using finite probes, softened kernels, and numerical regularization.

\section{Analytical setting and residual decomposition}\label{sec:model}

Let $\Omega\subset\R^3$ be a nonempty bounded smooth open set with
$\Sigma=\partial\Omega$ a finite disjoint union of compact connected
$C^\infty$ embedded surfaces. Here ``smooth open set'' includes the local
one-sided condition: near every boundary point, smooth coordinates identify
$\Omega$ with one side of a smooth graph. In particular, removed internal
surfaces, touching components, and self-intersections are excluded. The
outward normal $\nu$ is therefore well defined. The boundary components may
have arbitrary genus, and $\Omega$ and its complement may each have finitely
many connected components.
All spaces and pairings below are real. Write $\langle\cdot,\cdot\rangle$ for
the duality extending the surface $L^2$ inner product. Fix the scalar Sobolev
inner product induced by $(I-\Delta_\Sigma)^{s/2}$, where $\Delta_\Sigma$
is the nonpositive Laplace--Beltrami operator, and use componentwise norms
for ambient vector fields and their tangential subspaces. This fixes the
metric in the least-squares objectives below. Replacing it by an equivalent
norm preserves the type of estimates but can change the minimizer.

For the kernel $G$, single-layer potential $S$, and trace $V$ introduced
in \cref{sec:model_motivation}, define the double-layer boundary operator by
\[
 Kf(x)=\pv\int_\Sigma\partial_{\nu_y}G(x,y)f(y)\,dS_y.
\]
The $L^2$ adjoint is $K'$. With $i$ and $e$ denoting the $\Omega$ and
complementary sides, respectively, our convention is
\begin{equation}\label{eq:traces}
 \partial_\nu^i S\rho=K'\rho+\tfrac12\rho,
 \qquad \partial_\nu^e S\rho=K'\rho-\tfrac12\rho.
\end{equation}
Thus the average normal trace is $K'\rho$.

\begin{lemma}[Layer-potential facts used here]\label{lem:layer}
For every $t\in\R$, $V:H^t(\Sigma)\to H^{t+1}(\Sigma)$ is an
isomorphism. It is symmetric in the distributional duality extending
$L^2$. The operators $V,K,K'$ have pseudodifferential orders at most $-1,-1,-1$,
respectively, and satisfy $KV=VK'$. Consequently
\[
 A=V^{-1}K=K'V^{-1}\in\Psi^0(\Sigma),\qquad A^*=A
\]
is bounded on every $H^t(\Sigma)$. For smooth $\rho$,
\begin{equation}\label{eq:gradient}
 \nabla^{\pv}S\rho=\grad(V\rho)+\nu A(V\rho),
 \qquad K1=-\tfrac12.
\end{equation}
\end{lemma}
\begin{proof}
The standard smooth-boundary layer-potential calculus
\cite{McLean2000}, and the order-zero factorization
\cite[Sec.~2.3]{Ando2025}, give the stated orders,
the elliptic principal symbol $1/(2|\xi|)$ of $V$, the jump formulas
\eqref{eq:traces}, and the Calder\'on identity $KV=VK'$. These are the
classical potential-theory inputs to the argument. For completeness, the
global invertibility does not require connectedness. A distribution in
$\ker V$ is smooth by ellipticity. For such a density, integration by parts
over all regions, with the decay of $S\rho$ at infinity, gives
\[
 \langle\rho,V\rho\rangle=\int_{\R^3}|\nabla S\rho|^2\,dx.
\]
If $V\rho=0$, the potential vanishes in every bounded region by Dirichlet
uniqueness and in the unbounded region by uniqueness with decay. Its normal
jump gives $\rho=0$. Ellipticity makes $V$ Fredholm between the stated
Sobolev spaces. If $h\in H^{-t-1}(\Sigma)$ annihilates its range,
symmetry gives $Vh=0$ in $H^{-t}(\Sigma)$. Elliptic regularity and
the preceding injectivity argument give $h=0$. The closed range
therefore has zero annihilator and equals $H^{t+1}(\Sigma)$.
Thus $V$ is an isomorphism for every real $t$.

The Calder\'on identity gives $V^{-1}K=K'V^{-1}$, which is also the
formal adjoint of $V^{-1}K$. The bounded $L^2$ realization is self-adjoint.
Tangential differentiation of the trace and averaging
\eqref{eq:traces} give the gradient formula. Finally, the divergence
theorem gives the double-layer potential of density one as $-1$ in
$\Omega$ and zero in its complement. Its average boundary trace is
$K1=-1/2$.
\end{proof}

The operators involving $\nu$ are analytical tools for studying the
orientation-free constraints \eqref{eq:gr}. Lemma~\ref{lem:layer} confirms
$\mathcal G\nu=-1/2$ and $B_\nu=0$, the latter because
$B_\nu(\rho,\eta)=\langle V\rho,AV\eta\rangle-
\langle AV\rho,V\eta\rangle$.

Write
\[
 m-\nu=b\nu+\tau,\qquad\tau\cdot\nu=0.
\]
This decomposition is an analytical device relative to the true geometry.
It does not assume an orientation has already been computed. Define
\begin{equation}\label{eq:data}
 \gamma=Ab-\ds\tau,\qquad
 \D_{b,\tau}\phi=2\tau\cdot\grad\phi+
 \phi\ds\tau+bA\phi-A(b\phi).
\end{equation}
Surface integration by parts and self-adjointness of $A$ give
\begin{equation}\label{eq:master}
 \mathcal Gm+\tfrac12=V\gamma,\qquad
 B_m(\rho,V^{-1}\phi)=\langle V\rho,\D_{b,\tau}\phi\rangle.
\end{equation}
Indeed the tangential contribution to $\mathcal Gm$ is $-V\ds\tau$.
In the second identity, integration by parts of
$-\phi\tau\cdot\grad(V\rho)$ contributes
$\tau\cdot\grad\phi+\phi\ds\tau$, and transferring $A$ from
$V\rho$ contributes $-A(b\phi)$. These account for every term in
\eqref{eq:data}.

\section{Topology-aware families and identifiability}\label{sec:identifiability}

Associate a vertex with each component of $\R^3\setminus\Sigma$ and
an edge with each connected surface component. Root this adjacency graph
at the unbounded region.

\begin{lemma}[Region tree]\label{lem:tree}
The graph is a finite tree. A region at odd depth lies in $\Omega$ and
one at even depth lies in its complement.
\end{lemma}
\begin{proof}
A connected closed embedded surface separates $\R^3$ into exactly two
components. Each surface has two connected tubular half-collars,
disjoint from all other surface components. Each half-collar belongs
to one region, and separation puts the two sides in distinct regions.
Thus each surface defines exactly one edge. Every bounded region
meets one of these collars along its boundary, so there are only
finitely many regions. A transverse path between points in any two regions
crosses finitely many surfaces and proves connectedness of the adjacency
graph. For a fixed surface $\Gamma$, every other surface and every region
lies on one side of $\Gamma$. Any adjacency path crossing from one side to
the other must traverse its edge. Thus every edge is a bridge, proving
that the connected finite graph is a tree. The one-sided condition makes
membership in $\Omega$ switch across every edge. The root is in the
complement, proving the parity assertion.
\end{proof}

An edge joining depths $k-1$ and $k$ has depth $k$. Let
$\Gamma^{(k)}$ be the union of surfaces at depth $k$ and let $L$ be the
maximum depth. Define smooth functions on the disconnected surface by
\begin{equation}\label{eq:thresholds}
 \chi_k|_\Gamma=\boldsymbol 1_{\{d(\Gamma)\ge k\}},
 \quad 1\le k\le L,
 \qquad \Phi=(\chi_1,\ldots,\chi_L,x_1,x_2,x_3).
\end{equation}
In particular $\chi_1=1$.

\begin{lemma}[Strict threshold signs]\label{lem:sign}
For every $1\le k\le L$,
\[
 (-1)^kA\chi_k>0\quad\hbox{on }\Gamma^{(k)},
 \qquad c_k:=\min_{\Gamma^{(k)}}|A\chi_k|>0.
\]
\end{lemma}
\begin{proof}
Set $W_k=S(V^{-1}\chi_k)$. It is harmonic in every region, continuous
across each surface, has trace $\chi_k$, and tends to zero at infinity.
For $k=1$ it equals one in every bounded region. In the unbounded region,
apply the maximum principle after truncation by large balls and pass
to the limit using decay at infinity. The strong maximum principle
then gives $0<W_1<1$ there. At a depth-one boundary the outward
normal of this unbounded region is $-\nu$. Hopf's boundary point lemma~\cite[Lemma~3.4]{GilbargTrudinger2001} gives a strictly
negative derivative in direction $\nu$ from that region. The derivative
from the bounded child region is zero, so their average is $A1<0$.

For $k\ge2$, let a depth-$k$ surface separate its parent region
$R_{k-1}$ from its child region $R_k$. Every boundary of $R_k$ has depth
at least $k$, so $W_k=1$ throughout $R_k$. The parent region is bounded
and has its parent-facing boundary at depth $k-1$, with trace zero, and
at least one child-facing boundary at depth $k$, with trace one. Dirichlet
uniqueness and the strong maximum principle give $0<W_k<1$ in $R_{k-1}$.
Let $n_{k-1}$ be its outward normal at the selected child boundary.
Hopf's lemma gives $\partial_{n_{k-1}}W_k>0$. By parity,
$n_{k-1}=(-1)^k\nu$. The child-side derivative vanishes. Averaging the
two derivatives therefore gives the asserted sign of $A\chi_k$.
Compactness and smoothness give $c_k>0$.
\end{proof}

\begin{theorem}[Finite-family identifiability]\label{thm:id}
Suppose $m\in C^\infty(\Sigma,\R^3)$ satisfies the Gauss equation and
\[
 B_m(\rho,V^{-1}\phi)=0\quad
 \text{for every }\rho\in C^\infty(\Sigma),\ \phi\in\Phi.
\]
Then $m=\nu$. Consequently the full system \eqref{eq:gr} has exactly
one smooth solution, the outward unit normal.
\end{theorem}
\begin{proof}
Equations \eqref{eq:master} give $\gamma=0$ and $\D_{b,\tau}\phi=0$.
Eliminating $\ds\tau=Ab$, for any selected $\phi$ we obtain
\begin{equation}\label{eq:eliminate}
 2\tau\cdot\grad\phi+\phi Ab+bA\phi-A(b\phi)=0.
\end{equation}
For $\phi=1$ this is $bA1=0$, so Lemma~\ref{lem:sign} gives $b=0$
on the first layer. Suppose it vanishes on all layers shallower than $k$.
Then $b\chi_k=b$ everywhere. Restricting \eqref{eq:eliminate} with
$\phi=\chi_k$ to the $k$th layer gives $bA\chi_k=0$, hence $b=0$
there. Induction yields $b=0$ on $\Sigma$ and then $\ds\tau=0$.
For $\phi=x_j$, \eqref{eq:eliminate} reduces to
$2\tau\cdot\grad x_j=2\tau_j=0$. Thus $\tau=0$.
Feasibility of $\nu$ was already proved, and full reciprocity includes
all the selected families.
\end{proof}

If the exterior is connected, $L=1$ and four families suffice. If
$\Omega$ is connected and has bounded cavities, $L=2$ and five suffice,
independently of the number of cavities. These are sufficient counts,
not minimality claims. Each fixed probe is tested against every smooth
$\rho$ and therefore specifies a function-valued datum. No assertion
about $L+3$ scalar measurements is made. Constructing the threshold
families requires the region tree. The full formulation itself does not.

\section{Exact compatibility and reconstruction}\label{sec:compatibility}

Let smooth perturbed data satisfy
$\mathcal Gm=-1/2+g$ and $B_m(\rho,\eta)=E(\rho,\eta)$.
Assume $E$ admits a continuous linear representative
$R:C^\infty(\Sigma)\to C^\infty(\Sigma)$ through
\[
 E(\rho,\eta)=\langle V\rho,R(V\eta)\rangle.
\]
Set $\gamma=V^{-1}g$ and $r_\phi=R\phi$.

\begin{theorem}[Exact compatibility]\label{thm:compat}
The data have a smooth exact solution if and only if there are smooth
$b$ and smooth tangential $\tau$ such that
\begin{equation}\label{eq:compat}
 \gamma=Ab-\ds\tau,\qquad R=\D_{b,\tau}.
\end{equation}
When it exists the solution is unique. Moreover the only possible
candidate can be recovered from $\gamma$ and the $L+3$ selected slices:
\begin{align}
 b^\sharp|_{\Gamma^{(k)}}
 &=\left.\frac{r_{\chi_k}+\gamma-A b^\sharp_{<k}}
 {A\chi_k}\right|_{\Gamma^{(k)}},\label{eq:recoverb}\\
 2\tau_j^\sharp&=r_{x_j}+x_j\gamma-x_jAb^\sharp
 -b^\sharp Ax_j+A(b^\sharp x_j),\quad 1\le j\le3.\label{eq:recovert}
\end{align}
Here $b^\sharp_{<k}$ is the already recovered function on shallower
components, extended by zero to the other components. Exact compatibility
is equivalent to
\[
 \tau^\sharp\cdot\nu=0,\qquad
 \gamma=Ab^\sharp-\ds\tau^\sharp,\qquad
 R=\D_{b^\sharp,\tau^\sharp}.
\]
\end{theorem}
\begin{proof}
The first equivalence follows in both directions from \eqref{eq:master},
surjectivity of $V$ on smooth functions, and uniqueness of the
representing operator. The difference of two solutions belongs to the
homogeneous kernel in Theorem~\ref{thm:id}, so it vanishes.

For an exact pair, eliminate its divergence to obtain
\begin{equation}\label{eq:pertmaster}
 2\tau\cdot\grad\phi+\phi Ab+bA\phi-A(b\phi)
 =r_\phi+\phi\gamma.
\end{equation}
Since $b\chi_k=b-b_{<k}$, restriction to $\Gamma^{(k)}$ gives
$bA\chi_k=r_{\chi_k}+\gamma-Ab_{<k}$. Lemma~\ref{lem:sign} justifies
division, and induction proves \eqref{eq:recoverb}. Taking $\phi=x_j$
gives \eqref{eq:recovert}, since $\tau\cdot\grad x_j=\tau_j$.
Thus the stated tests are necessary. Conversely, the tests supply a
tangential pair satisfying \eqref{eq:compat}, already shown sufficient.
\end{proof}

\begin{proposition}[Antisymmetry is necessary but insufficient]
With $^*$ denoting the formal scalar $L^2$ adjoint in this proposition,
every compatible smooth operator satisfies $R^*=-R$ and has the form
\[
 R=2\tau\cdot\grad+M_{\ds\tau}+[M_b,A],
 \qquad [M_b,A]\in\Psi^{-1}(\Sigma).
\]
There are arbitrarily small nonzero smooth skew-adjoint operators $R$
whose selected slices all vanish and which, with $\gamma=0$, are
incompatible with the full system.
\end{proposition}
\begin{proof}
On a closed surface $(\tau\cdot\grad)^*=-\tau\cdot\grad-M_{\ds\tau}$,
and $[M_b,A]^*=-[M_b,A]$. The order bound follows from the scalar
pseudodifferential commutator rule for smooth $b$.

Choose smooth $L^2$-orthonormal $p,q$ orthogonal to the finite-dimensional
span of $\Phi$, and define
$Rf=\epsilon(p\langle q,f\rangle-q\langle p,f\rangle)$, with
$\epsilon\ne0$. This is a nonzero smoothing skew-adjoint operator and
$R\phi=0$ for all selected probes. With $\gamma=0$,
\eqref{eq:recoverb}--\eqref{eq:recovert} give $b^\sharp=\tau^\sharp=0$,
which would require $R=0$ if the full data were compatible. Scaling
$\epsilon$ makes the operator arbitrarily small in any fixed bounded
operator norm between Sobolev spaces. Thus finite-family compatibility
and full-operator compatibility are different questions.
\end{proof}

\section{Coercivity and least squares}\label{sec:least_squares}

Fix $s\ge0$. Define $H^s_{\mathrm{div}}(T\Sigma)$ as the completion
of smooth tangential fields in
$\|\tau\|_{H^s}^2+\|\ds\tau\|_{H^s}^2$, and put
\[
 X_s=H^s(\Sigma)\times H^s_{\mathrm{div}}(T\Sigma),\qquad
 \|(b,\tau)\|_{X_s}^2=\|b\|_{H^s}^2+\|\tau\|_{H^s}^2+
 \|\ds\tau\|_{H^s}^2.
\]
The completion embeds faithfully into distributions: a Cauchy sequence
has $H^s$ limits for $\tau$ and its divergence, and continuity of
distributional differentiation identifies the latter limit with
$\ds\tau$. In particular, $X_s$ is a Hilbert space of fields, not
formal pairs of unrelated limits. For fixed smooth $\phi$, the map
$(b,\tau)\mapsto\D_{b,\tau}\phi$ is bounded $X_s\to H^s$.

Let $N=L+3$, $Y_0=(H^s(\Sigma))^{N+1}$ with its product norm, and
\begin{equation}\label{eq:F}
 F_s(b,\tau)=\big(Ab-\ds\tau,
 \D_{b,\tau}\chi_1,\ldots,\D_{b,\tau}\chi_L,
 \D_{b,\tau}x_1,\D_{b,\tau}x_2,\D_{b,\tau}x_3\big).
\end{equation}

\begin{theorem}[Finite-family coercivity]\label{thm:coerc}
There are constants $0<c\le M<\infty$, depending on $\Omega$ and $s$,
such that
\[
 c\|x\|_{X_s}\le\|F_sx\|_{Y_0}\le M\|x\|_{X_s}
 \quad\text{for every }x\in X_s.
\]
\end{theorem}
\begin{proof}
Boundedness follows from smooth multiplication and boundedness of $A$.
For a smooth pair, the algebra in \eqref{eq:pertmaster} applies to its
own data. Restriction to an entire connected-component union and extension
by zero are bounded in every Sobolev order because components are disjoint.
Since $A\chi_k$ is smooth and bounded away from zero on layer $k$,
multiplication by its reciprocal is bounded on $H^s$ of that layer.
Equation \eqref{eq:recoverb}, in induction over $k$, therefore gives
\[
 \|b\|_{H^s}\le C_1\left(\|\gamma\|_{H^s}+
 \sum_{k=1}^L\|r_{\chi_k}\|_{H^s}\right).
\]
Equation \eqref{eq:recovert} and smooth multiplication give
\[
 \|\tau\|_{H^s}\le C_2\left(\|b\|_{H^s}+\|\gamma\|_{H^s}+
 \sum_{j=1}^3\|r_{x_j}\|_{H^s}\right).
\]
Finally $\ds\tau=Ab-\gamma$ bounds the divergence in $H^s$.
Combining these estimates and using equivalence of the finite sum norms
gives the lower bound for smooth pairs. Density and boundedness extend
both the reconstruction identities and this estimate to $X_s$.
\end{proof}

The constants include multiplication norms of $(A\chi_k)^{-1}$,
not only $c_k^{-1}$ when $s>0$, together with the norm of $A$, coordinate
multipliers, and the finite induction depth. No bound uniform over
degenerating geometries follows. Also $\gamma=V^{-1}g$ costs one Sobolev
derivative: $\|\gamma\|_{H^s}\asymp\|g\|_{H^{s+1}}$ on a fixed geometry.

We record the standard Hilbert-space consequence of the coercive estimate.

\begin{lemma}[Hilbert least squares for a bounded-below map]\label{lem:LS}
Let $T:X\to Y$ be bounded and linear between Hilbert spaces and satisfy
$\|Tx\|\ge c\|x\|$ with $c>0$. Its range is closed, and every
$d\in Y$ has a unique least-squares minimizer
\[
 x(d)=T^{-1}P_{\ran T}d,
 \qquad T^*Tx(d)=T^*d.
\]
Here $T^*$ is the Hilbert adjoint for the specified inner products on
$X$ and $Y$, including any graph terms and probe weights. Moreover
\[
 \|x(d_1)-x(d_2)\|\le c^{-1}\|d_1-d_2\|,
 \qquad \min_x\|Tx-d\|^2=\operatorname{dist}(d,\ran T)^2.
\]
\end{lemma}
\begin{proof}
If $Tx_n$ converges, the lower bound makes $x_n$ Cauchy. Completeness and
boundedness then show its data limit belongs to $\ran T$. The orthogonal
projection of $d$ onto this closed subspace is its unique nearest point.
Injectivity gives a unique preimage. Orthogonality of the residual gives
the normal equation. The inverse on the range has norm at most $1/c$,
and orthogonal projection has norm at most one, proving stability and
the distance identity.
\end{proof}

\begin{corollary}[Finite-family least squares]\label{cor:finiteLS}
For arbitrary $d_0\in Y_0$, $\min_{x\in X_s}\|F_sx-d_0\|^2$ has a
unique solution, with the stability estimate in Lemma~\ref{lem:LS}.
This is a finite number of function-valued families, each retaining
infinitely many tests in its free argument.
\end{corollary}

To retain full reciprocity, choose a sequence $(\psi_n)\subset
C^\infty(\Sigma)$ dense in its Fr\'echet topology with first $N$ members
equal to $\Phi$. Such a sequence can be obtained by enumerating finite
rational linear combinations of a real Laplace--Beltrami eigenbasis
and inserting these first $N$ probes. Smooth spectral expansions
converge in every Sobolev norm and hence in every smooth seminorm,
which gives the required density. Let $C_n$ bound the norm of the slice map
$x\mapsto\D_x\psi_n$ from $X_s$ to $H^s$. Choose $w_n>0$ with
$w_n=1$ for $n\le N$ and $\sum_{n>N}w_nC_n^2<\infty$.
For example, take $w_n=2^{-n}/(1+C_n^2)$ on the tail. Put
\[
 Y_s=H^s(\Sigma)\oplus\ell_w^2(H^s(\Sigma)),\qquad
 T_sx=(\gamma_x,(\D_x\psi_n)_{n\ge1}).
\]

\begin{theorem}[Weighted full-data least squares]\label{thm:fullLS}
$T_s:X_s\to Y_s$ is bounded and $\|T_sx\|_{Y_s}\ge c\|x\|_{X_s}$,
with the same lower constant as in Theorem~\ref{thm:coerc}. Its range
is closed, and every $d\in Y_s$ has a unique least-squares solution
with Lipschitz constant at most $1/c$. If $d=T_sx^\dagger+e$, then
\[
 \|x(d)-x^\dagger\|_{X_s}\le c^{-1}\|e\|_{Y_s}.
\]
Suppose $g\in C^\infty(\Sigma)$ and
$R:C^\infty(\Sigma)\to C^\infty(\Sigma)$ is continuous, and let
$d=(V^{-1}g,(R\psi_n)_{n\ge1})\in Y_s$. Then zero residual is equivalent
to the full reciprocity equations interpreted distributionally, together
with the Gauss equation. For these smooth data, zero residual is also
equivalent to exact admissibility in the sense of \cref{thm:compat},
and the minimizer is then their smooth solution.
Arbitrary sequences in $Y_s$ need not represent any continuous operator
on smooth functions.
\end{theorem}
\begin{proof}
The weight summability proves boundedness. Retaining the first $N$ slices
and the Gauss component gives $\|T_sx\|\ge\|F_sx\|\ge c\|x\|$.
Apply Lemma~\ref{lem:LS}. For the zero-residual assertion, for fixed
$x\in X_s$ the map $\phi\mapsto\D_x\phi$ is continuous
$C^\infty\to H^s$: each term in \eqref{eq:data} is bounded by finitely
many smooth seminorms of $\phi$ times $\|x\|_{X_s}$. The same continuity
into $H^s$ holds for the operator $R$. Equality on the dense
sequence extends to every smooth $\phi$. Surjectivity of $V$ on smooth
functions then recovers all bilinear tests in \eqref{eq:master}.

If the residual vanishes for the stated smooth data, the selected
data $\gamma$ and $r_\phi$ are smooth. The extended reconstruction
identities \eqref{eq:recoverb}--\eqref{eq:recovert} first give smooth
$b$ by induction over the layers, and then smooth $\tau$ from the
coordinate slices. The resulting pair satisfies the compatibility
conditions in \cref{thm:compat}. Conversely, any smooth exact
solution belongs to $X_s$ and has zero residual, so uniqueness of
the minimizer identifies it with that solution.
\end{proof}

For arbitrary data in $Y_s$, the minimizers lie in $X_s$. Smoothness,
pointwise normality, and unit length are not guaranteed.
The weighted data metric is
a specified mathematical choice, not a statistical assertion. Adding
positively weighted families preserves the coercive lower bound but can
increase the upper bound and therefore does not by itself improve a
condition number.

\Needspace{5\baselineskip}
\section{A point-cloud orientation algorithm}
\label{sec:approximation}

Let $x_1,\ldots,x_N$ be the normalized sample positions, and let
$q_j\in\R^3$ be vector coefficients. The implementation replaces the
fundamental solution by
\[
 G_\varepsilon(x,y)=\frac{1}{4\pi\sqrt{|x-y|^2+\varepsilon^2}},\qquad
 k_\varepsilon(x,y)=\nabla_yG_\varepsilon(x,y)
 =\frac{x-y}{4\pi(|x-y|^2+\varepsilon^2)^{3/2}}.
\]
For selected anchor positions $z_\ell$ on the sampled cloud, set
$p_{j\ell}=G_\varepsilon(z_\ell,x_j)$ and
$d_{j\ell}=k_\varepsilon(z_\ell,x_j)$. The finite Gauss and reciprocity
blocks are
\begin{align}
 (B_\varepsilon q)_i
 &=\frac1N\sum_{j=1}^N k_\varepsilon(x_i,x_j)\cdot q_j,\label{eq:finite_B}\\
 (C_{\varepsilon,\ell}q)_i
 &=\frac1N\sum_{j=1}^N
 \bigl[G_\varepsilon(x_i,x_j)d_{j\ell}
       -p_{j\ell}k_\varepsilon(x_i,x_j)\bigr]\cdot q_j.
 \label{eq:finite_C}
\end{align}
These blocks sample and regularize the kernel expressions motivating
the continuous model. The anchor columns do not construct the exact
densities $V^{-1}\chi_k$ or $V^{-1}x_j$, and the first test argument is
also sampled finitely. They therefore do not implement the
function-valued families of \cref{thm:id} exactly.

With a weighted neighborhood-graph difference operator $L_W$, the finite method fits
\begin{equation}\label{eq:finite_objective}
 \min_{q\in\R^{3N}}
 \|B_\varepsilon q+\tfrac12\mathbf1\|_2^2
 +\lambda_r\sum_\ell\|C_{\varepsilon,\ell}q\|_2^2
 +\lambda_g\|L_Wq\|_2^2+\lambda_0\|q\|_2^2.
\end{equation}
The nonnegative block weights use trace-based scaling in the implementation.
Graph and ridge terms provide numerical regularization of this finite fit.
The method uses diagonal variable scaling and LSQR~\cite{PaigeSaunders1982}
to solve \eqref{eq:finite_objective} approximately. Predicted nonzero
vectors are normalized before surface reconstruction.

The factor $1/N$ makes $q$ a coefficient relative to the empirical
sampling measure. For a strictly positive sampling density $p$ with respect to area, the
corresponding geometric field is formally $m=pq$, with target
$q=\nu/p$. Normalization removes this positive scale. The finite
constraints remain an approximation to the continuous model.

The Gauss and reciprocity blocks can be applied through shared scalar
and vector kernel evaluations. Define the scalar action
\[
 (S_\varepsilon f)_i=\frac1N\sum_{j=1}^N
 G_\varepsilon(x_i,x_j)f_j.
\]
Writing $p_\ell=(p_{j\ell})_j$ and $d_\ell=(d_{j\ell})_j$, the
reciprocity action in \eqref{eq:finite_C} takes the form
\[
 C_{\varepsilon,\ell}q
 =S_\varepsilon(d_\ell\cdot q)-B_\varepsilon(p_\ell q),
\]
where both products inside the operators are pointwise.
The implementation evaluates these actions through a hierarchy of
near and far interactions. Nearby blocks are evaluated directly,
while distant interactions use aggregated source moments and stored
far-field coefficients. Corresponding transpose actions supply the
adjoint required by LSQR. This organization reuses the kernel routines
across anchors and avoids assembling the full stacked least-squares
matrix. The hierarchical actions approximate the dense kernel blocks.

The computational sequence is to normalize positions, choose anchors
and a neighborhood graph, set the kernel and block weights, and apply
diagonally scaled LSQR using these forward and adjoint actions. The
recovered nonzero vectors are normalized and passed to surface
reconstruction. The weight normalization and stopping rule are specified
in \cref{app:implementation}. \Cref{sec:empirical} records the fixed
configuration used for the experiments. The continuous results concern
the exact boundary model and do not supply a convergence guarantee
for this finite algorithm.

\section{Experiment Results}
\label{sec:empirical}

We compare the finite GR implementation with G3R on analytic surfaces and a
retrospective multi-dataset collection.
The fixed configurations, reconstruction settings, and multi-dataset cohort
construction are described in \cref{app:experimental-protocol}.

\Needspace{8\baselineskip}
For predicted unit normals $\widehat n_i$ and corresponding reference unit
normals $n_i$, the percentage of correctly oriented normals is
\begin{equation}\label{eq:empirical-pco}
 \mathrm{PCO}=\frac{100}{N}\sum_{i=1}^{N}
 \mathbf{1}_{\{\widehat n_i\cdot n_i>0\}}.
\end{equation}
The indicator is set to zero for invalid predictions. No reference-dependent
global sign correction is applied.
Let $\widehat S$ and $S$ denote the reconstructed and reference triangle meshes,
and define $d(z,M)=\inf_{w\in M}\|z-w\|_2$. With independent area-uniform samples
$x_i\in\widehat S$ and $y_j\in S$, the reported surface distance is
\begin{equation}\label{eq:empirical-cd}
 \mathrm{CD}(\widehat S,S)=\frac12\left[
 \frac1K\sum_{i=1}^{K}d(x_i,S)
 +\frac1K\sum_{j=1}^{K}d(y_j,\widehat S)\right],
 \qquad K=200{,}000.
\end{equation}
This is a Monte Carlo estimate of the area-averaged bidirectional
\emph{unsquared} point-to-surface distance. Each query uses the nearest
triangle on the complete opposite mesh. We report $10^4\mathrm{CD}/D$ in
\cref{tab:analytic-surfaces} and $10^3\mathrm{CD}/D$ in
\cref{tab:empirical-clean}, where
$D=\|b_{\max}(S)-b_{\min}(S)\|_2$ and $b_{\max},b_{\min}$ are the
coordinatewise extrema of the reference vertices.

To measure localized surface deviations, we also estimate the Hausdorff distance
\begin{equation}\label{eq:empirical-hd}
 \mathrm{HD}(\widehat S,S)=\max\left\{
 \sup_{x\in\widehat S}d(x,S),\;\sup_{y\in S}d(y,\widehat S)\right\}.
\end{equation}
Using the same $K$ samples per direction as in \cref{eq:empirical-cd},
the reported estimate is
\begin{equation}\label{eq:empirical-hd-sampled}
 \mathrm{HD}_K(\widehat S,S)=\max\left\{
 \max_{1\leq i\leq K}d(x_i,S),\;\max_{1\leq j\leq K}d(y_j,\widehat S)\right\}.
\end{equation}
This finite-sample maximum is a lower bound on the continuous mesh Hausdorff
distance. Using the same reference length $D$, we report
$10^4\mathrm{HD}_K/D$ in \cref{tab:analytic-surfaces} and
$10^3\mathrm{HD}_K/D$ in \cref{tab:empirical-clean}.

\subsection{Analytic surfaces}\label{sec:analytic-experiments}

We use nine analytic configurations to examine orientation and reconstruction
under controlled changes in sampling density, genus, connected components,
cavities, and layer separation. They comprise a unit sphere, a nonuniformly
sampled unit sphere, a torus, two separated spheres, a spherical domain with a
toroidal cavity, two configurations of three concentric spherical boundaries,
an ellipsoid, and three concentric ellipsoidal boundaries. The torus has major
radius $1$ and minor radius $0.35$. The cavity uses the same torus inside a
sphere of radius $2$. The separated spheres have radii $1$ and $0.7$ and
centers $(\mp1.5,0,0)$. The nested spheres have radii $(1.5,1,0.5)$, and
the close sphere layers have radii $(1.5,1.25,1)$. The ellipsoid has semiaxes
$(1,0.72,0.48)$. Three homothetic copies with scale factors $1.5$, $1.25$,
and $1$ give the close ellipsoid layers. 

Each configuration supplies one clean cloud of 50,000 points. Sampling is uniform in surface area, with component counts
proportional to area, except for the nonuniform sphere, whose density is
$(1+0.8z)/(4\pi)$. All nine configurations use the frozen GR and G3R
settings in Appendix \cref{app:experimental-protocol}.
Point orientation is scored against exact analytic normals after predictions. Besides PCO, we report the mean
angular error $N^{-1}\sum_i\arccos(\widehat n_i\cdot n_i)$ in degrees. Each predicted field is passed
to the same local screened Poisson reconstruction with depth 10 and point
weight 2.
The surface metrics use the same definitions, 200,000 area samples per
direction. Here $D$ is the reference mesh's bounding-box diagonal.

\begin{table}[t]
\centering
\small
\caption{Nine analytic configurations (50,000 points each, fixed defaults). Bold marks the better displayed value within each method pair.}
\label{tab:analytic-surfaces}
\setlength{\tabcolsep}{0pt}
\renewcommand{\arraystretch}{1.0}
\begin{tabular}{@{}>{\raggedright\arraybackslash}p{0.26\linewidth}*{8}{>{\centering\arraybackslash}p{0.0925\linewidth}}@{}}
\toprule
\multirow{2}{*}{Configuration} & \multicolumn{2}{c}{PCO (\%) $\uparrow$} & \multicolumn{2}{c}{Mean angle ($^\circ$) $\downarrow$} & \multicolumn{2}{c}{$10^4\mathrm{CD}/D$ $\downarrow$} & \multicolumn{2}{c}{$10^4\mathrm{HD}_K/D$ $\downarrow$} \\
\cmidrule(lr){2-3}\cmidrule(lr){4-5}\cmidrule(lr){6-7}\cmidrule(lr){8-9}
 & G3R & GR & G3R & GR & G3R & GR & G3R & GR \\
\midrule
Sphere & \textbf{100} & \textbf{100} & 0.78 & \textbf{0.53} & 0.48 & \textbf{0.46} & 6.68 & \textbf{6.58} \\
Nonuniform sphere & \textbf{100} & 99.998 & \textbf{1.14} & 1.23 & 0.87 & \textbf{0.67} & 29.85 & \textbf{17.21} \\
Torus & \textbf{100} & \textbf{100} & 4.73 & \textbf{1.69} & 0.56 & \textbf{0.46} & 7.04 & \textbf{6.20} \\
Separated spheres & \textbf{100} & \textbf{100} & 1.51 & \textbf{0.67} & \textbf{0.35} & \textbf{0.35} & 5.15 & \textbf{4.79} \\
Torus cavity & \textbf{100} & \textbf{100} & 2.61 & \textbf{1.04} & 0.64 & \textbf{0.50} & 7.69 & \textbf{7.52} \\
Nested spheres & \textbf{100} & \textbf{100} & 2.31 & \textbf{0.90} & 0.74 & \textbf{0.46} & 8.88 & \textbf{6.31} \\
Close sphere layers & \textbf{100} & \textbf{100} & 5.06 & \textbf{1.07} & 1.66 & \textbf{0.51} & 23.55 & \textbf{12.46} \\
Ellipsoid & \textbf{100} & \textbf{100} & 1.77 & \textbf{0.59} & \textbf{0.37} & 0.38 & 7.16 & \textbf{7.12} \\
Close ellipsoid layers & \textbf{100} & \textbf{100} & 6.79 & \textbf{1.74} & 1.58 & \textbf{0.71} & 17.31 & \textbf{9.20} \\
\bottomrule
\end{tabular}
\end{table}

\Cref{tab:analytic-surfaces} reports all 18 method--configuration pairs.
GR attains 100\% PCO on eight configurations and 99.998\% on the nonuniform
sphere, with one incorrectly oriented point among 50,000. G3R attains
100\% PCO on all nine configurations. GR has the lower mean angular error
on eight configurations. The nonuniform sphere gives $1.23^\circ$ for GR
and $1.14^\circ$ for G3R. On the close ellipsoid layers, the respective
mean angles are $1.74^\circ$ and $6.79^\circ$.
GR also gives the lower surface distance on seven configurations. G3R has
slightly lower distances on the separated spheres and the single ellipsoid.
For the close sphere layers, $10^4\mathrm{CD}/D$ is $0.51$ for GR and
$1.66$ for G3R. For the close ellipsoid layers, the values are $0.71$
and $1.58$. These measurements distinguish correct orientation signs
from angular accuracy and the distance of the reconstructed surface.

GR has the lower sampled Hausdorff distance on all nine configurations.
For the close sphere layers, $10^4\mathrm{HD}_K/D$ is $12.46$ for GR and
$23.55$ for G3R. For the close ellipsoid layers, the values are $9.20$
and $17.31$, respectively.

\begin{figure}[!htbp]
  \centering
  \includegraphics[width=0.6\linewidth]{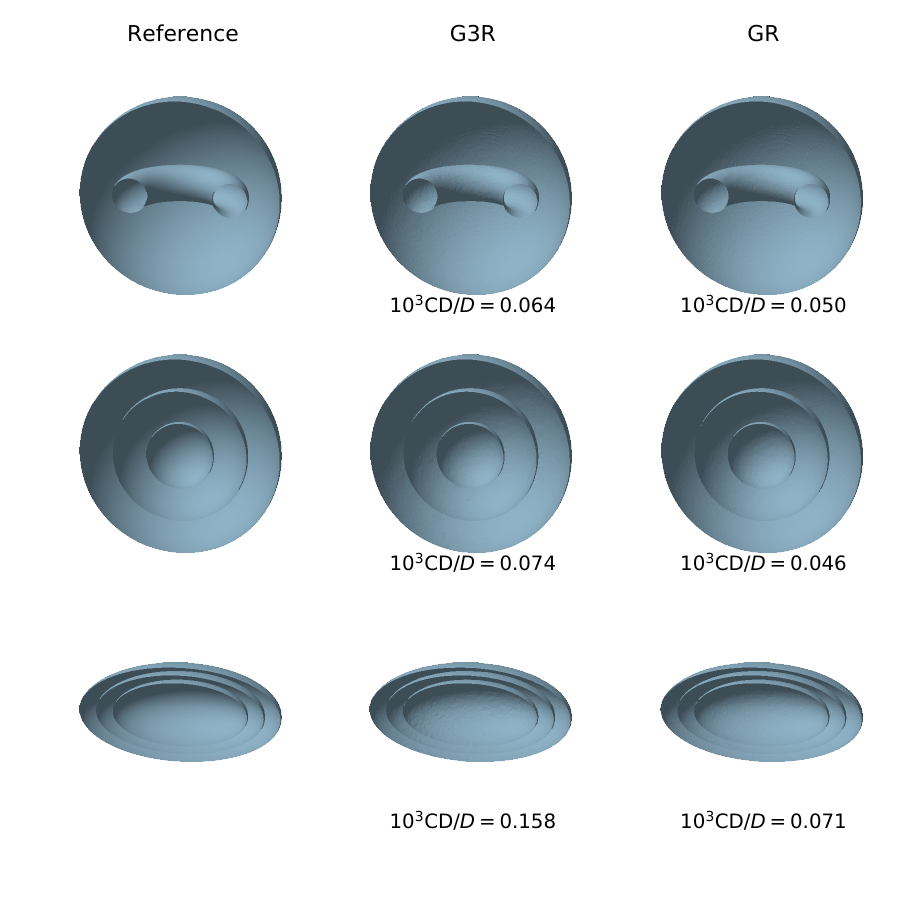}
  \caption{Analytic references and reconstructions from
  50,000-point inputs. Columns show the reference, G3R, and GR.}
  \label{fig:analytic-reconstruction}
\end{figure}

\Cref{fig:analytic-reconstruction} displays the toroidal cavity,
nested spheres, and close ellipsoid layers. The cutaways expose internal
boundaries. Together with the complete table,
they show the reconstructed cavity and layered geometry under the fixed
point-cloud protocol.

\subsection{Multi-dataset comparison}\label{sec:multi-dataset}
The multi-dataset comparison uses 187 reference-compatible model: 86 ABC, 10 FAMOUS, and 91 Thingi10K.
All inputs contain 50,000 points per cloud. 

\begin{table}[!htbp]
\centering
\small
\caption{Clean 50,000-point inputs, fixed defaults, and 187 reference-compatible models. Bold marks the best value in each metric--dataset row.}
\label{tab:empirical-clean}
\setlength{\tabcolsep}{10pt}
\renewcommand{\arraystretch}{1.08}
\begin{tabular}{@{}llrr@{}}
\toprule
Metric & Dataset & G3R & GR \\
\midrule
\multirow{4}{*}{PCO (\%) $\uparrow$} & FAMOUS  & 96.15 & \textbf{98.35} \\
 & ABC  & 94.73 & \textbf{96.79} \\
 & Thingi10K & 97.05 & \textbf{98.13} \\
 & All  & 95.93 & \textbf{97.53} \\
\midrule
\multirow{4}{*}{$10^3\mathrm{CD}/D$ $\downarrow$} & FAMOUS  & 0.645 & \textbf{0.243} \\
 & ABC  & 1.084 & \textbf{0.483} \\
 & Thingi10K & 0.701 & \textbf{0.429} \\
 & All & 0.874 & \textbf{0.444} \\
\midrule
\multirow{4}{*}{$10^3\mathrm{HD}_K/D$ $\downarrow$} & FAMOUS  & 20.198 & \textbf{9.577} \\
 & ABC & 26.384 & \textbf{16.541} \\
 & Thingi10K & 20.742 & \textbf{13.887} \\
 & All  & 23.307 & \textbf{14.877} \\
\bottomrule
\end{tabular}
\end{table}

\Cref{tab:empirical-clean} reports clean inputs,
with metrics grouped by dataset and methods in columns.
Boldface marks the better value in each row.
GR has higher aggregate clean PCO and lower aggregate clean normalized
surface distance than G3R.
GR also has the lower mean sampled Hausdorff distance: the overall means of
$10^3\mathrm{HD}_K/D$ are $14.877$ for GR and $23.307$ for G3R.

\begin{figure}[!htbp]
\centering
\includegraphics[width=0.8\linewidth,keepaspectratio]{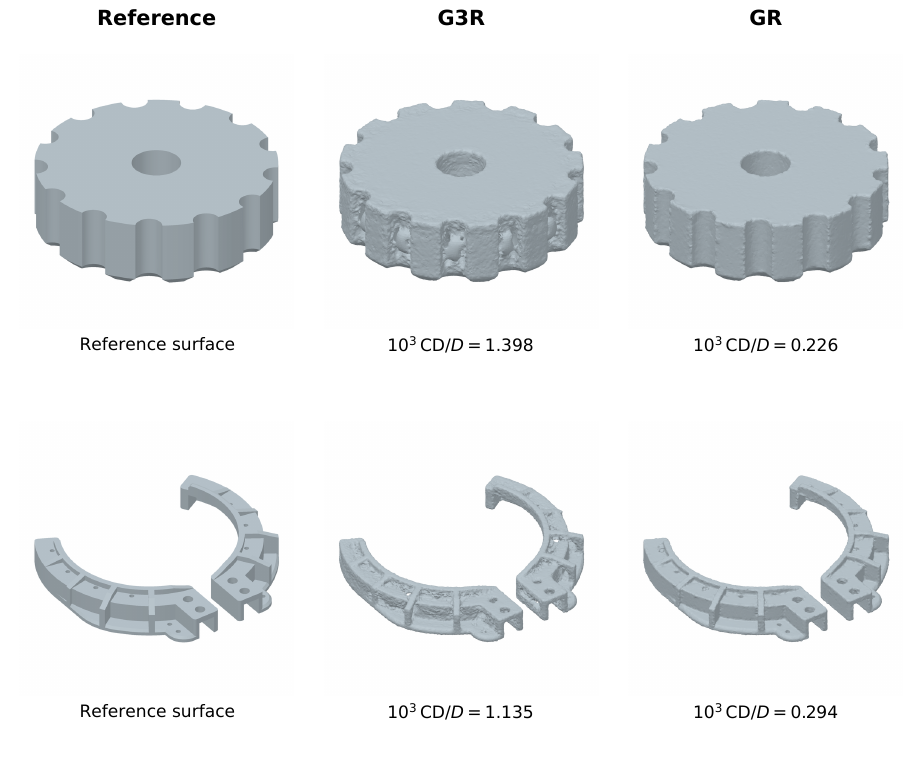}
\caption{Reconstruction examples from ABC.}
\label{fig:qualitative-abc}
\end{figure}
\begin{figure}[!htbp]
\centering
\includegraphics[width=0.8\linewidth,keepaspectratio]{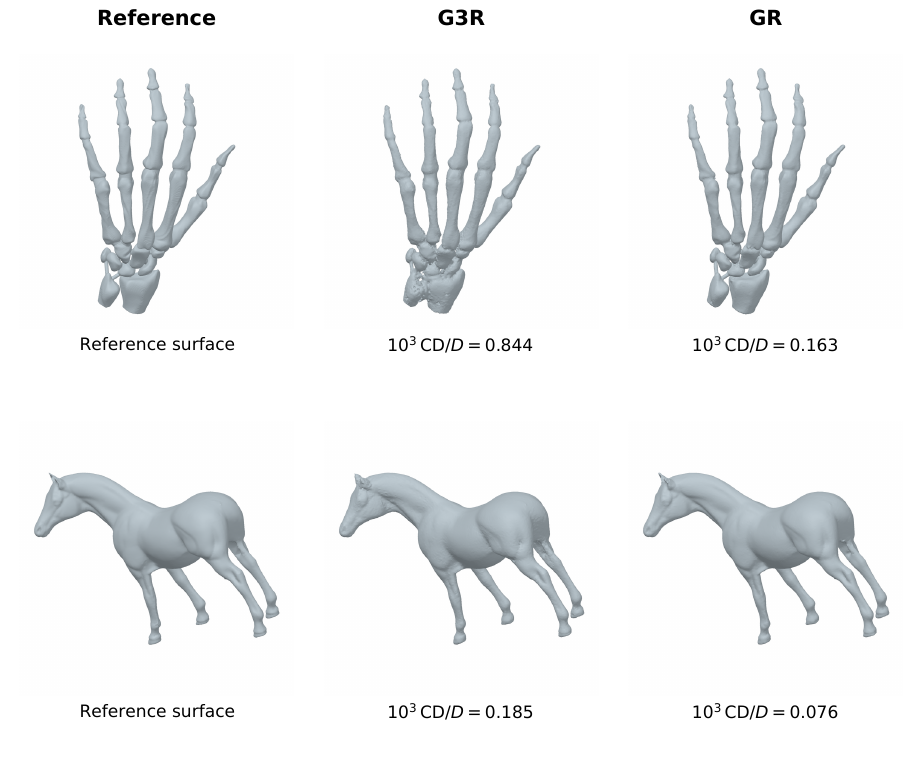}
\caption{Reconstruction examples from FAMOUS.}
\label{fig:qualitative-famous}
\end{figure}

\Cref{fig:qualitative-abc,fig:qualitative-famous}
show two examples each from ABC and FAMOUS.
The figures use the same
50,000-point inputs, fixed defaults, reconstruction settings. All three surfaces within a row
share the camera, scale, material, and lighting, with no geometric editing
for display.

The ABC examples retain the main part geometry and openings under GR,
although small-scale surface irregularities remain. The hand example
in \cref{fig:qualitative-famous} shows closer agreement with the reference
at the wrist under GR. More pronounced irregularities are visible there
for G3R. The horse example shows relatively close results
across methods.
These selected views illustrate the recorded clean-input behavior of the
point-cloud algorithm.

\section{Discussion}\label{sec:discussion}

The continuous result identifies a structural division of labor. Gauss
couples the normal coefficient to tangential divergence. Reciprocity with
threshold traces removes the remaining normal ambiguity through the
region tree. Coordinate traces then remove the tangential field. The
proof accommodates disconnected material, multiple cavities, positive
genus, and arbitrary finite nesting under the stated one-sided smooth-domain
hypothesis. It does not include cracks, open boundaries, self-intersections,
or nonmanifold junctions.

The stability statement is also specific. Its constants depend on the
geometry, the Sobolev order, and the reciprocal threshold responses, and
the original Gauss datum is measured one Sobolev derivative higher than
the recovered coefficient. The full-data metric uses deliberately chosen
probe weights. The bounds apply to the stated continuous data spaces
on the fixed surface.
The topology-aware families provide an analytical recovery mechanism
on the exact support. Extracting the necessary nesting information from
unoriented samples is a separate problem.

The point-cloud algorithm uses softened kernels, empirical quadrature,
finite reciprocity probes, numerical regularization, and an iterative
solve. Its convergence is outside the present continuous analysis.
Connecting sampled constraints to the
continuous model remains a direction for future work.

\section{Conclusion}

Green reciprocity and the Gauss formula define a linear continuous model
whose unique smooth solution is the outward unit normal on a bounded,
locally one-sided smooth domain with finitely many boundary components.
A finite collection of function-valued probe families gives an explicit
recovery sequence. This reconstruction yields a criterion for exact
full-data compatibility and geometry-dependent least-squares stability
in the specified Sobolev spaces.

A point-cloud algorithm approximates this continuous model using
hierarchical kernel evaluation and scaled LSQR. In retrospective
comparisons with G3R on 187 models using fixed benchmark configurations,
GR achieves higher aggregate PCO and lower aggregate normalized
surface distance on clean inputs.

\appendix
\section{Finite weights and stopping rule}\label{app:implementation}

For completeness, the graph in \eqref{eq:finite_objective} is the undirected
union of $k$-nearest-neighbor edges in normalized coordinates, with duplicate
edges removed. For an edge $e=(i,j)$ let $\ell_e=|x_i-x_j|$,
$h=\max(\operatorname{median}_e\ell_e,10^{-12})$, and
$w_e=\exp[-(\ell_e/h)^2]$. Then
$(L_Wq)_e=\sqrt{w_e}(q_i-q_j)$ and
$\deg_i=\sum_{e\ni i}w_e$.

Let $T_B$ and $T_C$ denote the squared Frobenius norms of the Gauss and
stacked reciprocity blocks as estimated by the backend's column-moment
routines. These routines use the same near/far approximation as the
hierarchical operator. Negative values in the estimated reciprocity
diagonal are clamped to zero. With the dimensionless multipliers
$\alpha=1$, $\beta=5$, and $r=10^{-8}$, the weights are
\[
 \lambda_r=\frac{\alpha T_B}{\max(T_C,10^{-30})},\qquad
 T_P=T_B+\lambda_rT_C,\qquad
 \lambda_g=\frac{\beta T_P}{\max(3\sum_i\deg_i,10^{-30})},\qquad
 \lambda_0=\frac{rT_P}{3N}.
\]
For each point index $j$ and Cartesian component $a$, the variable scaling
is $s_{ja}=[\max(\widehat d_{ja},10^{-30})]^{-1/2}$, where
$\widehat d_{ja}$ is the estimated diagonal of the complete normal matrix.
Let $\mathsf A z-d$ denote the resulting scaled stacked residual.
The stopping diagnostic is
\[
 \frac{\|\mathsf A^{\mathsf T}(\mathsf A z-d)\|_2}
 {\max(\|\mathsf A^{\mathsf T}d\|_2,10^{-30})}.
\]
It is checked every 20 iterations and at the final iterate, with tolerance
$2\times10^{-6}$ and a 60-iteration cap.
Reaching the cap does not certify that this tolerance was attained.
This stopping diagnostic measures the finite solver residual.

\section{Experimental protocol and cohort construction}
\label{app:experimental-protocol}

\subsection{Fixed configurations and reconstruction}
GR uses 64 anchor probes, a hierarchical backend, and at most 60 LSQR
iterations. The frozen G3R schedule uses 10 steepest-descent and 20
conjugate-gradient iterations with degree-two polynomial test functions.
The settings and coordinate normalizations are retained in the accompanying
numerical records and kept fixed across models.
The same screened Poisson reconstruction method~\cite{ScreenedPoisson2013},
with depth 10 and point weight 2, follows each predicted normal field.

\subsection{Multi-dataset cohort and sampling}
The historical collection contains 222 models from ABC~\cite{Koch2019ABC},
FAMOUS as distributed with Points2Surf~\cite{Erler2020Points2Surf}, and
Thingi10K~\cite{Zhou2016Thingi10K}.
The reference meshes use the processed Points2Surf distribution.
A closed-surface and sampled-nesting compatibility screen retains 202 models.
This is a reference-compatibility proxy. 
Of the 18 designated development models, 15 belong to this 202-model pool.
Removing those 15 gives the primary cohort of 187 models: 86 ABC, 10 FAMOUS,
and 91 Thingi10K. 


\FloatBarrier
\bibliographystyle{siamplain}
\bibliography{references}

@inproceedings{Hoppe1992,
  author = {Hoppe, Hugues and DeRose, Tony and Duchamp, Tom and McDonald, John and Stuetzle, Werner},
  title = {Surface Reconstruction from Unorganized Points},
  booktitle = {Proceedings of SIGGRAPH 1992},
  publisher = {Association for Computing Machinery},
  address = {New York, NY, USA},
  pages = {71--78},
  year = {1992},
  doi = {10.1145/133994.134011}
}

@article{Jacobson2013,
  author = {Jacobson, Alec and Kavan, Ladislav and Sorkine-Hornung, Olga},
  title = {Robust Inside-Outside Segmentation Using Generalized Winding Numbers},
  journal = {ACM Transactions on Graphics},
  volume = {32},
  number = {4},
  pages = {33:1--33:12},
  year = {2013},
  doi = {10.1145/2461912.2461916}
}

@article{Lin2022,
  author = {Lin, Siyou and Xiao, Dong and Shi, Zuoqiang and Wang, Bin},
  title = {Surface Reconstruction from Point Clouds without Normals by Parametrizing the {Gauss} Formula},
  journal = {ACM Transactions on Graphics},
  volume = {42},
  number = {2},
  pages = {14:1--14:19},
  year = {2023},
  doi = {10.1145/3554730}
}

@article{Lin2024WNNC,
  author = {Lin, Siyou and Shi, Zuoqiang and Liu, Yebin},
  title = {Fast and Globally Consistent Normal Orientation Based on the Winding Number Normal Consistency},
  journal = {ACM Transactions on Graphics},
  volume = {43},
  number = {6},
  pages = {189:1--189:19},
  year = {2024},
  doi = {10.1145/3687895}
}

@inproceedings{Wu2026,
  author = {Wu, Zhonghao and Xiao, Dong and Chen, Renjie},
  title = {Surface Reconstruction from Unoriented Points via {Green}'s 3rd Identity},
  booktitle = {ACM SIGGRAPH 2026 Conference Papers},
  publisher = {Association for Computing Machinery},
  address = {New York, NY, USA},
  pages = {110:1--110:10},
  year = {2026},
  doi = {10.1145/3799902.3811154}
}

@book{McLean2000,
  author = {McLean, William},
  title = {Strongly Elliptic Systems and Boundary Integral Equations},
  publisher = {Cambridge University Press},
  year = {2000}
}

@book{GilbargTrudinger2001,
  author = {Gilbarg, David and Trudinger, Neil S.},
  title = {Elliptic Partial Differential Equations of Second Order},
  edition = {2nd},
  publisher = {Springer},
  year = {2001},
  doi = {10.1007/978-3-642-61798-0}
}

@article{Ando2025,
  author = {Ando, Kazunori and Kang, Hyeonbae and Miyanishi, Yoshihisa and Putinar, Mihai},
  title = {{Carleman} Factorization of Layer Potentials on Smooth Domains},
  journal = {Archive for Rational Mechanics and Analysis},
  volume = {249},
  pages = {35},
  year = {2025},
  doi = {10.1007/s00205-025-02106-y}
}

@article{ScreenedPoisson2013,
 author = {Kazhdan, Michael and Hoppe, Hugues},
 title = {Screened {Poisson} Surface Reconstruction},
 journal = {ACM Transactions on Graphics},
 volume = {32}, number = {3}, pages = {29:1--29:13},
 year = {2013}, doi = {10.1145/2487228.2487237}
}

@article{PaigeSaunders1982,
 author = {Paige, Christopher C. and Saunders, Michael A.},
 title = {{LSQR}: An Algorithm for Sparse Linear Equations and Sparse Least Squares},
 journal = {ACM Transactions on Mathematical Software},
 volume = {8}, number = {1}, pages = {43--71},
 year = {1982}, doi = {10.1145/355984.355989}
}

@inproceedings{Koch2019ABC,
  author = {Koch, Sebastian and Matveev, Albert and Jiang, Zhongshi and Williams, Francis and Artemov, Alexey and Burnaev, Evgeny and Alexa, Marc and Zorin, Denis and Panozzo, Daniele},
  title = {{ABC}: A Big {CAD} Model Dataset for Geometric Deep Learning},
  booktitle = {Proceedings of the IEEE/CVF Conference on Computer Vision and Pattern Recognition},
  pages = {9601--9611},
  year = {2019},
  url = {https://openaccess.thecvf.com/content_CVPR_2019/html/Koch_ABC_A_Big_CAD_Model_Dataset_for_Geometric_Deep_Learning_CVPR_2019_paper.html}
}

@inproceedings{Erler2020Points2Surf,
  author = {Erler, Philipp and Guerrero, Paul and Ohrhallinger, Stefan and Mitra, Niloy J. and Wimmer, Michael},
  title = {{Points2Surf} Learning Implicit Surfaces from Point Clouds},
  booktitle = {Computer Vision -- ECCV 2020},
  series = {Lecture Notes in Computer Science},
  volume = {12350},
  pages = {108--124},
  publisher = {Springer},
  year = {2020},
  doi = {10.1007/978-3-030-58558-7_7},
  url = {https://link.springer.com/chapter/10.1007/978-3-030-58558-7_7}
}

@misc{Zhou2016Thingi10K,
  author = {Zhou, Qingnan and Jacobson, Alec},
  title = {{Thingi10K}: A Dataset of 10,000 {3D}-Printing Models},
  year = {2016},
  eprint = {1605.04797},
  archivePrefix = {arXiv},
  primaryClass = {cs.GR},
  doi = {10.48550/arXiv.1605.04797},
  url = {https://arxiv.org/abs/1605.04797v2}
}

@article{Xu2023GCNO,
  author = {Xu, Rui and Dou, Zhiyang and Wang, Ningna and Xin, Shiqing and Chen, Shuangmin and Jiang, Mingyan and Guo, Xiaohu and Wang, Wenping and Tu, Changhe},
  title = {Globally Consistent Normal Orientation for Point Clouds by Regularizing the Winding-Number Field},
  journal = {ACM Transactions on Graphics},
  volume = {42},
  number = {4},
  pages = {111:1--111:15},
  year = {2023},
  doi = {10.1145/3592129},
  url = {https://arxiv.org/abs/2304.11605}
}

@article{Ma2025AGR,
  author = {Ma, Yueji and Shen, Jialu and Meng, Yanzun and Xiao, Dong and Shi, Zuoqiang and Wang, Bin},
  title = {Anisotropic {Gauss} Reconstruction and Global Orientation with Octree-based Acceleration},
  journal = {Computer Graphics Forum},
  volume = {44},
  number = {5},
  pages = {e70199},
  year = {2025},
  doi = {10.1111/cgf.70199}
}

@article{Wang2026Electrostatic,
  author = {Wang, Zihan and Ma, Long and Wei, Guangshun and Li, Jiaze and Zhou, Yuanfeng},
  title = {An Electrostatic Field-Driven Method for Point Cloud Normal Orientation},
  journal = {Computer Graphics Forum},
  pages = {e70604},
  year = {2026},
  doi = {10.1111/cgf.70604},
  note = {Published online November 13, 2026}
}

@article{Jakob2019Parallel,
  author = {Jakob, J. and Buchenau, C. and Guthe, M.},
  title = {Parallel Globally Consistent Normal Orientation of Raw Unorganized Point Clouds},
  year = {2019},
  doi = {10.1111/cgf.13797},
  journal = {Computer Graphics Forum},
  volume = {38},
  number = {5},
  pages = {163--173}
}

@article{Metzer2021Dipole,
  author = {Metzer, Gal and Hanocka, Rana and Zorin, Denis and Giryes, Raja and Panozzo, Daniele and Cohen-Or, Daniel},
  title = {Orienting point clouds with dipole propagation},
  year = {2021},
  doi = {10.1145/3450626.3459835},
  journal = {ACM Transactions on Graphics},
  volume = {40},
  number = {4},
  pages = {165:1--165:14}
}

@inproceedings{Gotsman2024Linear,
  author = {Gotsman, Craig and Hormann, Kai},
  title = {A Linear Method to Consistently Orient Normals of a {3D} Point Cloud},
  year = {2024},
  doi = {10.1145/3641519.3657429},
  booktitle = {ACM SIGGRAPH 2024 Conference Papers},
  pages = {1--10}
}

@article{Huang2024Stochastic,
  author = {Huang, Guojin and Fang, Qing and Zhang, Zheng and Liu, Ligang and Fu, Xiao-Ming},
  title = {Stochastic Normal Orientation for Point Clouds},
  year = {2024},
  doi = {10.1145/3687944},
  journal = {ACM Transactions on Graphics},
  volume = {43},
  number = {6},
  pages = {1--12}
}

@article{Huang2019Variational,
  author = {Huang, Zhiyang and Carr, Nathan and Ju, Tao},
  title = {Variational implicit point set surfaces},
  year = {2019},
  doi = {10.1145/3306346.3322994},
  journal = {ACM Transactions on Graphics},
  volume = {38},
  number = {4},
  pages = {1--13}
}

@article{Hou2022IPSR,
  author = {Hou, Fei and Wang, Chiyu and Wang, Wencheng and Qin, Hong and Qian, Chen and He, Ying},
  title = {Iterative {Poisson} Surface Reconstruction ({iPSR}) for Unoriented Points},
  year = {2022},
  doi = {10.1145/3528223.3530096},
  journal = {ACM Transactions on Graphics},
  volume = {41},
  number = {4},
  pages = {128:1--128:13}
}

@article{Barill2018FastWinding,
  author = {Barill, Gavin and Dickson, Neil G. and Schmidt, Ryan and Levin, David I. W. and Jacobson, Alec},
  title = {Fast winding numbers for soups and clouds},
  year = {2018},
  doi = {10.1145/3197517.3201337},
  journal = {ACM Transactions on Graphics},
  volume = {37},
  number = {4},
  pages = {43:1--43:12}
}

@inproceedings{Kazhdan2006Poisson,
  author = {Kazhdan, Michael and Bolitho, Matthew and Hoppe, Hugues},
  title = {{Poisson} Surface Reconstruction},
  booktitle = {Proceedings of the Fourth Eurographics Symposium on Geometry Processing},
  year = {2006},
  pages = {61--70},
  url = {https://hhoppe.com/poissonrecon.pdf}
}

@inproceedings{Peng2021SAP,
  author = {Peng, Songyou and Jiang, Chiyu and Liao, Yiyi and Niemeyer, Michael and Pollefeys, Marc and Geiger, Andreas},
  title = {Shape As Points: A Differentiable {Poisson} Solver},
  booktitle = {Advances in Neural Information Processing Systems},
  volume = {34},
  year = {2021},
  url = {https://pengsongyou.github.io/sap}
}

@inproceedings{Fu2025Delaunay,
  author = {Fu, Rao and Zheng, Jianmin and Yu, Liang},
  title = {Consistent Normal Orientation for {3D} Point Clouds via Least Squares on {Delaunay} Graph},
  booktitle = {Proceedings of the IEEE/CVF Conference on Computer Vision and Pattern Recognition},
  year = {2025},
  pages = {16932--16942},
  url = {https://openaccess.thecvf.com/content/CVPR2025/html/Fu_Consistent_Normal_Orientation_for_3D_Point_Clouds_via_Least_Squares_CVPR_2025_paper.html}
}

@article{Baratchart2021Decomposition,
  author = {Baratchart, L. and Gerhards, C. and Kegeles, A.},
  title = {Decomposition of {$L^2$}-Vector Fields on {Lipschitz} Surfaces: Characterization via Null-Spaces of the Scalar Potential},
  journal = {SIAM Journal on Mathematical Analysis},
  volume = {53},
  number = {4},
  pages = {4096--4117},
  year = {2021},
  doi = {10.1137/20M1387754}
}

@article{Ma2025CAGR,
  author = {Ma, Yueji and Xiao, Dong and Shi, Zuoqiang and Wang, Bin},
  title = {Convection Augmented {Gauss} Reconstruction for Unoriented Point Clouds},
  journal = {ACM Transactions on Graphics},
  volume = {44},
  number = {5},
  pages = {173:1--173:18},
  year = {2025},
  doi = {10.1145/3750723}
}

@article{Cuel2015RobustGeometry,
  author = {Cuel, Louis and Lachaud, Jacques-Olivier and M{\'e}rigot, Quentin and Thibert, Boris},
  title = {Robust Geometry Estimation Using the Generalized {Voronoi} Covariance Measure},
  journal = {SIAM Journal on Imaging Sciences},
  volume = {8},
  number = {2},
  pages = {1293--1314},
  year = {2015},
  doi = {10.1137/140977552}
}

@article{Law2026CreaseNormals,
  author = {Law, Ho and Kang, Sung Ha},
  title = {Crease-Aware Normal Vectors from Unstructured Point Clouds},
  journal = {Journal of Mathematical Imaging and Vision},
  volume = {68},
  number = {4},
  eid = {37},
  pagetotal = {17},
  year = {2026},
  doi = {10.1007/s10851-026-01318-5}
}

@article{Zhao2000Variational,
  author = {Zhao, Hong-Kai and Osher, Stanley and Merriman, Barry and Kang, Myungjoo},
  title = {Implicit and Nonparametric Shape Reconstruction from Unorganized Data Using a Variational Level Set Method},
  journal = {Computer Vision and Image Understanding},
  volume = {80},
  number = {3},
  pages = {295--314},
  year = {2000},
  doi = {10.1006/cviu.2000.0875}
}

@incollection{He2021FastSurface,
  author = {He, Yuchen and Huska, Martin and Kang, Sung Ha and Liu, Hao},
  title = {Fast Algorithms for Surface Reconstruction from Point Cloud},
  booktitle = {Mathematical Methods in Image Processing and Inverse Problems},
  series = {Springer Proceedings in Mathematics \& Statistics},
  volume = {360},
  publisher = {Springer},
  address = {Singapore},
  pages = {61--80},
  year = {2021},
  doi = {10.1007/978-981-16-2701-9_4}
}

@article{He2020Curvature,
  author = {He, Yuchen and Kang, Sung Ha and Liu, Hao},
  title = {Curvature Regularized Surface Reconstruction from Point Clouds},
  journal = {SIAM Journal on Imaging Sciences},
  volume = {13},
  number = {4},
  pages = {1834--1859},
  year = {2020},
  doi = {10.1137/20M1314525}
}

@article{Liu2026PCASurface,
  author = {Liu, Hao},
  title = {A {PCA} Based Model for Surface Reconstruction from Incomplete Point Clouds},
  journal = {SIAM Journal on Imaging Sciences},
  volume = {19},
  number = {1},
  pages = {1--34},
  year = {2026},
  doi = {10.1137/24M1716495}
}

@article{Liang2013ConvexSurface,
  author = {Liang, Jian and Park, Frederick and Zhao, Hongkai},
  title = {Robust and Efficient Implicit Surface Reconstruction for Point Clouds Based on Convexified Image Segmentation},
  journal = {Journal of Scientific Computing},
  volume = {54},
  pages = {577--602},
  year = {2013},
  doi = {10.1007/s10915-012-9674-8}
}

@article{Wang2021Threshold,
  author = {Wang, Dong},
  title = {An Efficient Iterative Method for Reconstructing Surface from Point Clouds},
  journal = {Journal of Scientific Computing},
  volume = {87},
  number = {1},
  eid = {38},
  pagetotal = {21},
  year = {2021},
  doi = {10.1007/s10915-021-01457-4}
}

@misc{Hu2026ThresholdCurvature,
  author = {Hu, Yang and Liu, Hao and Wang, Dong and Zeng, Tieyong},
  title = {A Thresholding Based Operator-Splitting Method for Curvature-Regularized Surface Reconstruction},
  howpublished = {arXiv:2607.29584 [math.NA]},
  year = {2026},
  note = {Preprint, version 2},
  doi = {10.48550/arXiv.2607.29584}
}
\end{document}